\documentclass[a4paper,fleqn]{cas-sc}

\usepackage[numbers]{natbib}
\usepackage{epsfig,amssymb,amsfonts}
\usepackage{amsmath,amsfonts,amssymb}
\usepackage{algorithm}
\usepackage{algpseudocode}
\usepackage{graphicx}
\usepackage{caption}
\usepackage{epstopdf}
\usepackage{braket}
\usepackage[labelformat=simple]{subcaption}
\makeatletter
\renewcommand\p@subfigure{\thefigure}
\makeatother

\begin{document}
\let\WriteBookmarks\relax
\def\floatpagepagefraction{1}
\def\textpagefraction{.001}
\shorttitle{Gaussian dynamical decoupling}
\shortauthors{D. Stefanatos and E. Paspalakis}

\title [mode = title]{Optimal dynamical decoupling of a quantum-dot qubit from a phonon bath}

\author{D. Stefanatos}[orcid=0000-0002-3945-4304]
\cormark[1]

\credit{Conceptualization of this study, Methodology, Software}

\affiliation{organization={Materials Science Department, University of Patras},
                addressline={Rion},
                city={Patras},
                postcode={26504},
                country={Greece}}

\author{E. Paspalakis}[orcid=0000-0001-5206-2244]


\credit{Data curation, Writing - Original draft preparation}

\cortext[cor1]{Corresponding author}


\begin{abstract}
We consider a qubit encoded in the ground and exciton states of a spherical GaAs/InGaAs quantum dot coupled to a phonon bath and for the corresponding spectral density function, which is a cubic function of frequency with Gaussian cutoff, we optimize the locations of $\pi$-pulses in a dynamical decoupling sequence. We obtain optimality conditions for the timings, which can be solved numerically, and demonstrate that the optimized sequence surpasses Uhrig dynamical decoupling, which does not take into consideration the specific noise spectrum. The present work is expected to be useful for quantum technology applications involving quantum dots, where extending the life of qubits in the presence of decoherence is of utmost importance.
\end{abstract}



\begin{keywords}
Quantum Control \sep Dynamical Decoupling \sep Decoherence \sep Quantum Information \sep Quantum Error Correction \sep Quantum Dots \sep Solid State Qubits \sep Excitons
\end{keywords}

\maketitle

\section{Introduction}
\label{sec:intro}

Dynamical decoupling (DD) is a quantum control method where a series of pulses \cite{Viola98,Ban98} or a continuous control \cite{Kurizki08} are applied to a quantum system with the aim to decouple it from its environment, reducing thus unwanted effects like for example decoherence. DD traces its origins to nuclear magnetic resonance (NMR) and specifically spin-echo pulse sequences \cite{Hanh50, Purcell54}, where a $\pi$-pulse in the middle of evolution time is used to refocus the different chemical shift (resonance frequency) of the spins in the ensemble, or periodic sequences of $\pi$-pulses are utilized to counteract the undesirable influence of the environment \cite{Meiboom58}. The present work focuses on pulsed DD.

Following the NMR tradition, in the initially proposed decoupling sequences the pulses were equidistant and applied in a deterministic order; as a consequence, these schemes are referred to as periodic DD (PDD) \cite{Viola98,Ban98,Capellaro06,Witzel07}. A first deviation from PDD came with random DD, where the applied pulses are randomly selected from an available set \cite{Viola05,Kern05} or some pulse characteristics are random variables \cite{Jing14}. It was also soon realized that the locations of the pulses may be exploited as an extra degree of freedom to further suppress decoherence; concatenated DD \cite{Lidar05} takes advantage of this flexibility. A major breakthrough in that direction came with the invention of Uhrig DD (UDD) \cite{UhrigPRL07,UhrigErr,Uhrig08,Sarma08}, where the pulse timings are selected so the resulting filter function (applied to the noise spectrum) is optimized in the sense that its value and first derivatives vanish at the initial time, reducing in this way decoherence. UDD was experimentally verified in Refs \cite{Biercuk09,Du09,Lange10}. In a similar spirit to UDD, the optimized noise filtration DD (OFDD) \cite{Uys09} uses the pulse timings which minimize the integral of the absolute square of the filter function. Both UDD and OFDD are universal, in the sense that they do not take into account the specific noise spectrum of the environment. If this spectrum is known, further improvement can be achieved by choosing the pulse locations to minimize the full decoherence function, not just quantities related to the filter function of the applied pulses. This approach was taken in Ref. \cite{Biercuk09}, where the DD sequence was numerically optimized for a given experimental noise environment, as well as in theoretical works for power-law \cite{Pasini10} and Ohmic \cite{Pan10} noise spectra. Ref. \cite{West10} integrates two UDD sequences along the transverse and longitudinal directions to suppress general decoherence. In Ref. \cite{Lidar13} numerically optimized DD sequences were constructed using a genetic algorithm to select the pulses, while in Ref. \cite{Moritz17} machine learning was used to obtain piecewise constant decoupling sequences. The methodology of composite pulses was exploited in Ref. \cite{Genov17} to design DD sequences which also compensate pulse imperfections. Numerical optimization is employed in Ref. \cite{Cappellaro18} to calculate the characteristics of the decoupling pulses (including the timings), as well as in Ref. \cite{Yang22} to achieve robust DD, while Ref. \cite{Peng22} utilizes deep reinforcement learning to ensure robustness. Machine learning is also used in Refs. \cite{Cai22,Morazotti24} to optimize continuous DD, while DD sequences were tested on the IBM quantum computer in Ref. \cite{Lopez22,Ezzell23}. Finally, in the recent work Ref. \cite{BurgarthDD1}, the efficiency of PDD for spin-boson models is evaluated, while in Ref. \cite{Wang25} DD is used to protect quantum gates.

Semiconductor quantum dots constitute a popular testbed for modern quantum technologies \cite{Michler17}. They are capable of emitting single photons with high purity and tunability on demand \cite{Senellart17}, as is necessary in quantum communication, and also suitable to encode qubits in their energy levels for quantum computation \cite{Burkard23}. A major advantage of quantum dots is the easy integration into solid-state devices and photonic circuits, which makes them a promising platform for scalable quantum communications and computing. Their drawback is that the fidelity of the corresponding qubits is limited by various decoherence processes \cite{Burkard23}. 

In this work, we consider a two-level system encoded in the ground and exciton states of a spherical
GaAs/InGaAs quantum dot coupled to a bath of phonons.
Following the steps of Refs. \cite{Pasini10,Pan10}, we optimize the pulse locations of a DD sequence for the specific spectral density of this system, which is a cubic function of frequency with Gaussian cutoff. We derive optimality equations satisfied by the optimal timings, which can be solved numerically. We demonstrate that the DD sequence optimized for the particular noise spectrum, which we call Gaussian DD (GDD) because in the corresponding optimality conditions enter Gaussian functions, outperforms universal UDD, which does not take into account the specific spectral density function.

The paper unfolds as follows. In the next section we present the system under consideration and the basics of UDD, in Sec. \ref{sec:optimization} we derive the optimality conditions for the pulse timings under the particular spectral density function and in Sec. \ref{sec:results} we compare with UDD, while Sec. \ref{sec:conclusion} completes the present study.

\section{Dynamical decoupling for a quantum-dot qubit}
\label{sec:DD}

We consider a quantum-dot qubit with ground state $ |0\rangle $ and excited state the exciton state $ |X\rangle $.
Several experimental studies \cite{Ramsay10b,Ramsay11} suggest that the major dephasing mechanism in quantum dots is the interaction with acoustic phonons
\begin{equation}
\label{coupling}
\hat{H}_I = \frac{1}{2}\hat{\sigma}_z \sum_q (g_q \hat{b}_q + g_q^* \hat{b}_q^{\dagger}),
\end{equation}
where $ \hat{b}_q $ ($ \hat{b}_q^{\dagger} $) denote the annihilation (creation) operators for the acoustic phonon mode with wavevector $ q $ and $ g_q $ the exciton-phonon coupling matrix element, which depends on the wavevector $q$ and is usually proportional to the deformation potential and the phonon energy. The exciton-phonon interaction is characterized by the spectral density function $ J(\omega) = \sum_q |g_q|^2 \delta(\omega - \omega_q) $, representing the energy distribution of phonon modes coupled to the quantum dot. For spherical GaAs/InGaAs quantum dots the spectral density function is \cite{Nazir16,Luker19,Ramsay10b}
\begin{equation}
\label{sdensity}
J(\omega) = \alpha \omega^{3} e^{-\left(\frac{\omega}{\omega_{c}}\right)^{2}}
\end{equation}
with
\begin{equation}
\label{J0}
\alpha = \frac{\hbar A}{\pi k_B}
\end{equation}
and $ A = 11.2 \ \text{fs/K} $, $ \hbar \omega_c = 2 \ \text{meV} $. The cubic dependence at low frequencies reflects the density of states of acoustic phonons, while the higher frequency cutoff arises because of the quantum dot finite size. 

Usually in the literature the quantum dot interacts with the phonon bath via the operator $\ket{X}\bra{X}$, while in the present work we use the operator $\hat{\sigma}_z/2=(\ket{X}\bra{X}-\ket{0}\bra{0})/2$. The two viewpoints are equivalent since $\ket{X}\bra{X}=\hat{\sigma}_z/2+I/2$ and the identity operator does not couple the quantum dot to the phonons. We additionally mention that in Ref. \cite{Nazir16} the quantum dot is initially coupled to the phonons through a linear combination of $\ket{X}\bra{X}$ and $\ket{0}\bra{0}$, but then the ground state term is removed by subtracting a quantity proportional to the identity, leaving only the $\ket{X}\bra{X}$ term.

Let $t$ denote the total evolution time of the quantum-dot qubit coupled to the phonon environment. The dynamical decoupling sequence consists of $n$ instantaneous $\pi$-pulses, applied at instances $0 < t_1 < t_2 < \ldots < t_n < t$. In the following we use the normalized timings $\delta_j=t_j/t$ and also define $\delta_0=0$ and $\delta_{n+1}=1$, corresponding to the initial and final times, respectively. The decoupling is achieved because each pulse essentially inverts the sign of the interaction in the coupling Hamiltonian (\ref{coupling}). As explained in detail in Refs. \cite{UhrigPRL07,Uhrig08}, the coherence decay under the DD sequence can be expressed by the decoherence factor
\begin{equation}
\label{DF}
\text{DF} = e^{-2\chi(t)},
\end{equation}
with the decoherence function in the exponent being
\begin{equation}
\label{chi_int}
\chi(t)=\int_{0}^{\infty}  \frac{S(\omega)}{\omega^{2}} \left|y_{n}(\omega t)\right|^{2}  d \omega.
\end{equation}
The smaller is $\chi(t)$ (the higher is DF), the better performs the DD sequence.
In the above equation, the noise spectrum $S(\omega)$ is related to the bath spectral density via
\begin{equation}
\label{S}
S(\omega) = \frac{1}{4}J(\omega) \coth{\left(\frac{\beta \hbar\omega}{2}\right)},
\end{equation}
where
\begin{equation}
\label{beta}
\beta = \frac{1}{k_BT}
\end{equation}
is essentially the inverse of the bath temperature $T$, while the filter function $y_{n}(\omega t)$ for $n$ pulses is
\begin{equation}
y_{n}(\omega t) = 1 + (-1)^{n+1} e^{i \omega t} + 2 \sum_{j=1}^{n}(-1)^{j} e^{i \omega t \delta_{j}}   = \sum_{j=0}^{n+1}2^{q_j}(-1)^{j} e^{i \omega t \delta_{j}},
\end{equation}
where we have followed Ref. \cite{Pasini10} to express the sum in a compact way, unified for all the timings, by defining the coefficients
\begin{equation}
\label{q}
q_j=
\begin{cases}
0, & \text{if} \quad j= 0, n+1 \\
1, & \text{if} \quad j \in \left\{1, 2, \ldots,n\right\}
\end{cases}.
\end{equation}
These coefficients are also used in the other basic Ref. \cite{Pan10}.

In Ref. \cite{UhrigPRL07}, Uhrig derived a nice analytical expression for the timings $\delta_j$ which minimize the first $n$ derivatives of the filter function at $t=0$,
\begin{equation}
\label{Uhrig}
\delta_j = \sin^2\left[\frac{\pi j}{2(n+1)}\right].
\end{equation}
Note that this method does not take into account the specific nature of the bath.
It turns out that the Uhrig dynamical decoupling (UDD) sequence is more suitable for suppressing decoherence for baths with a hard cutoff \cite{Uhrig08}.
In subsequent works, optimal sequences which minimize the whole decoherence function for power-law \cite{Pasini10} and ohmic \cite{Pan10} noise spectrum were derived.
In the present study we find the timings $\delta_j$ minimizing the decoherence function (\ref{chi_int}) for the spectral density (\ref{sdensity}) of the phonon bath for semiconductor quantum dots.

\section{Optimization of the pulse timings for the phonon bath}
\label{sec:optimization}

\begin{figure}[h]
    \centering
   \includegraphics[width=0.5\textwidth]{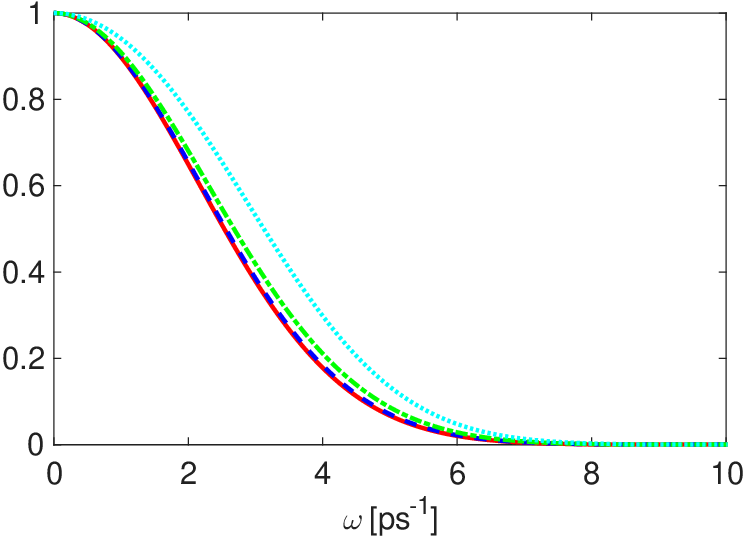} 
   \vspace{-0cm}
    \caption{Gaussian function $e^{-\omega^2/\omega_c^2}$ (red solid line) and normalized spectral function $2\beta\hbar S(\omega)/\alpha\omega^2$ for three different temperatures, $ T = 10 \ \text{K} $ (cyan dotted line), $ T = 20 \ \text{K} $ (green dashed-dotted line), and $ T = 50 \ \text{K} $ (blue dashed line).}
    \label{fig:approx}
\end{figure}

For the exciton-phonon interaction, the spectral function multiplying the squared magnitude of the filter function in the integrand of $\chi(t)$  becomes
\begin{equation}
\label{spectral}
\frac{S(\omega)}{\omega^{2}} =\frac{1}{4}\alpha \omega \coth{\left(\frac{\beta\hbar \omega}{2}\right)} e^{-\left(\frac{\omega}{\omega_{c}}\right)^{2}}.
\end{equation}
Now, the key observation is that
for temperatures such that $\beta\hbar \omega_{c} \ll 1 \Rightarrow \frac{\hbar \omega_{c}}{k_{B} T} \ll 1$ it is $\coth{(\beta\hbar \omega/2)}\approx 2/(\beta \hbar\omega)$, thus
\begin{equation}
\label{gaussian}
\frac{S(\omega)}{\omega^{2}} \approx \frac{\alpha}{2\beta\hbar} e^{-\left(\frac{\omega}{\omega_{c}}\right)^{2}}
\end{equation}
is approximated by a Gaussian. In Fig. \ref{fig:approx} we plot the spectral function (\ref{spectral}) for various temperatures along with the Gaussian approximation (\ref{gaussian}), and observe a good agreement even for low temperatures for the cutoff frequency $ \hbar \omega_c = 2 \ \text{meV} $ considered here. Since this approximation concerns the spectral kernel $S(\omega)/\omega^2$, its validity depends on temperature through $\beta$ and not directly on the total evolution time or the pulse number. The approximation ceases to be valid for very low temperatures, for example $ T = 1 \ \text{K} $. We defer the detailed investigation of such cases to future work.

Under this Gaussian approximation the decoherence function becomes
\begin{equation}
\chi(t)= \frac{\alpha}{2\beta\hbar} \int_{0}^{\infty} e^{-\left(\frac{\omega}{\omega_{c}}\right)^{2}}\left|y_{n}(\omega t)\right|^{2} d \omega.
\end{equation}
But
\begin{eqnarray}
\label{y2}
\left|y_{n}(\omega t)\right|^{2} &=& y_{n}(\omega t)y^*_{n}(\omega t) \nonumber\\
&=& \sum_{j=0}^{n+1}2^{q_j}(-1)^{j}e^{i \omega t \delta_{j}} \sum_{k=0}^{n+1}2^{q_k}(-1)^{k} e^{-i \omega t\delta_{k}}  \nonumber\\
&=& \sum_{j=0}^{n+1} \sum_{k=0}^{n+1}2^{q_j+q_k}(-1)^{j+k} e^{i \omega t\left(\delta_{j}-\delta_{k}\right)}\nonumber\\
&=& \sum_{j=0}^{n} \sum_{k>j}^{n+1}2^{q_j+q_k}(-1)^{j+k} [e^{i \omega t\left(\delta_{j}-\delta_{k}\right)} + e^{i \omega t\left(\delta_{k}-\delta_{j}\right)}] \nonumber\\
&+& \sum_{j=0}^{n+1}2^{2q_j}(-1)^{2j} \quad (\text{diagonal terms}) \nonumber\\
&=& \sum_{j=0}^{n} \sum_{k>j}^{n+1}2^{q_j+q_k+1}(-1)^{j+k}\cos{\left[\omega t\left(\delta_{k}-\delta_{j}\right)\right]}  \nonumber\\
&+& 4n+2 \quad (\text{diagonal terms}),
\end{eqnarray}
thus
\begin{eqnarray}
\label{chi}
\chi(t) &=& \frac{\alpha}{2\beta\hbar}\Bigg\{\sum_{j=0}^{n} \sum_{k>j}^{n+1}2^{q_j+q_k+1}(-1)^{j+k} \int_{0}^{\infty} e^{-\left(\frac{\omega}{\omega_{c}}\right)^{2}}\cos{\left[\omega t\left(\delta_{k}-\delta_{j}\right)\right]} d \omega
+ (4n+2)\int_{0}^{\infty} e^{-\left(\frac{\omega}{\omega_{c}}\right)^{2}} d \omega \Bigg\}\nonumber \\
&=& \frac{\alpha\omega_c}{\beta\hbar}\sqrt{\pi}\Bigg\{\sum_{j=0}^{n} \sum_{k>j}^{n+1}2^{q_j+q_k-1}(-1)^{j+k} e^{-\left[\frac{\omega_{c} t\left(\delta_{k}-\delta_{j}\right)}{2}\right]^{2}} +n+\frac{1}{2} \Bigg\},
\end{eqnarray}
where we have used the relation
\begin{equation}
\int_{0}^{\infty} e^{-a x^{2}} \cos b x=\frac{1}{2} \sqrt{\frac{\pi}{a}} e^{-\frac{b^{2}}{4 a}}.
\end{equation}




To simplify the analysis we define
\begin{equation}
I = \frac{1}{\sqrt{\pi}}\frac{\beta\hbar}{\alpha\omega_c}\chi
\end{equation}
and observe from Eq. (\ref{chi}) that in $\chi$ and thus in $I$ there are $n+1$ terms containing $\delta_m$, for $m=1, 2, \ldots, n$, specifically
\begin{equation}
\sum_{k>m}^{n+1}2^{q_m+q_k-1}(-1)^{m+k} e^{-\left[\frac{\omega_{c} t\left(\delta_{k}-\delta_{m}\right)}{2}\right]^{2}} \nonumber \\
+ \sum_{j=0}^{j<m}2^{q_j+q_m-1}(-1)^{j+m} e^{-\left[\frac{\omega_{c} t\left(\delta_{m}-\delta_{j}\right)}{2}\right]^{2}}
= \sum_{j\neq m}^{n+1}2^{q_j+q_m-1}(-1)^{j+m} e^{-\left[\frac{\omega_{c} t\left(\delta_{m}-\delta_{j}\right)}{2}\right]^{2}},
\end{equation}
where the right hand side is obtained by changing the summation index from $k$ to $j$ in the first term of the left hand side.
Only these terms contribute to the partial derivative of $I$ with respect to $\delta_m$, thus
\begin{equation}
\frac{\partial I}{\partial \delta_{m}} = (\omega_ct)^2\sum_{j\neq m}^{n+1}2^{q_j+q_m-2}(-1)^{j+m+1} (\delta_{m}-\delta_{j}) e^{-\left[\frac{\omega_{c} t\left(\delta_{m}-\delta_{j}\right)}{2}\right]^{2}}.
\end{equation}
Note that in Eqs. (\ref{y2}) and (\ref{chi}) the terms which are independent of the timings do not contribute to the above derivatives and could have been omitted in this analysis. We nevertheless keep the whole expression because we want to put emphasis on the decoherence function $\chi(t)$, which is used in the next section to quantify the obtained results, avoiding the distraction with handy but artificial quantities.

The optimal timings $\delta_m$ should satisfy the conditions $\partial I/\partial \delta_{m} =0$ which, after some simplifications, give the optimality equations
\begin{equation}
\label{optimality}
\sum_{j\neq m}^{n+1}2^{q_j-1}(-1)^{j} (\delta_{m}-\delta_{j}) e^{-\left[\frac{\omega_{c} t\left(\delta_{m}-\delta_{j}\right)}{2}\right]^{2}} = 0
\end{equation}
for $m = 1, 2, \ldots, n$.
Note that, if we define the timings vector
\begin{equation}
\vec{\delta} = \left(\delta_{1}, \delta_{2}, \ldots \delta_{n}\right)^{T},
\end{equation}
then the optimality conditions can be expressed as
\begin{equation}
c_{mm}\delta_m+\sum^n_{0<j\neq m}c_{mj}\delta_j = b_m
\end{equation}
or, in more compact form, as
\begin{equation}
C(\vec{\delta}) \cdot \vec{\delta}=\vec{b},
\end{equation}
with matrix $C=\left\{c_{mj}\right\}$ having the following
diagonal
\begin{equation}
c_{mm} = \frac{1}{2}\left\{(-1)^{n+1}+e^{\left(\frac{\omega_{c} t}{2}\right)^{2}\left[(1-\delta_m)^2-\delta_m^2\right]}\right\}
+ \sum_{0<j\neq m}^{n}(-1)^{j} e^{\left(\frac{\omega_{c} t}{2}\right)^{2}\left[(1-\delta_m)^2-(\delta_m-\delta_j)^2\right]}
\end{equation}
and off-diagonal
\begin{equation}
c_{mj} = (-1)^{j+1} e^{\left(\frac{\omega_{c} t}{2}\right)^{2}\left[(1-\delta_m)^2-(\delta_m-\delta_j)^2\right]}, \quad m\neq j
\end{equation}
elements, while
\begin{equation}
\vec{b} = \frac{1}{2}(-1)^{n+1}(1,1, \ldots 1)^{T}
\end{equation}
is a constant vector.

We close this section by observing that optimality conditions (\ref{optimality}) differ from the corresponding relations for UDD \cite{UhrigPRL07}
\begin{equation}
\label{Utimings}
\sum_{j=1}^{n+1}2^{q_j}(-1)^{j} \delta_{j}^m = 0,
\end{equation}
$m = 1, 2, \ldots, n$, with solution given in Eq. (\ref{Uhrig}). Eqs. (\ref{optimality}) take into account the Gaussian spectral function (\ref{gaussian}), we thus characterize the corresponding sequence as Gaussian dynamical decoupling (GDD) and we expect it to surpass the universal UDD in the case of the phonon bath considered here.

\section{Numerical results}
\label{sec:results}

For the spectral density function (\ref{sdensity}) we use the cutoff frequency $\omega_c = 2 \ \text{meV}/\hbar\approx3.0385 \ \text{ps}^{-1}$ and parameter
$ A = 11.2 \ \text{fs/K} $ in coefficient $\alpha$ given in Eq. (\ref{J0}), values which are experimentally relevant and commonly used for GaAs/InGaAs quantum dots \cite{Nazir16,Luker19,Ramsay10b}. Since the cutoff frequency is fixed and in the optimality conditions (\ref{optimality}) enters the product $\omega_c t$, we obtain numerical results for three different values of the total evolution time $t = 1, 3, 5 \ \text{ps}$, which are relevant for pulsed experiments with quantum dots. For each value of $t$ and for several pulse numbers $n$ we numerically calculate the GDD timings $\delta_j$. Instead of numerically solving the optimality equations (\ref{optimality}), we actually minimize numerically the ``potential energy" given in Eq. (\ref{chi}). This allows us to use with some modifications an existing matlab program for constrained electrostatic nonlinear optimization \cite{matlab25}, which finds the positions of a finite number of electrons in a conducting body by minimizing their total potential energy, subject to the constraint of lying inside the body. This program utilizes the fmincon method. Here, the ``conducting body" is the $[0 \; 1]$ segment, the number of electrons whose positions should be optimized is the number of pulses while there are also two electrons with fixed locations at $\delta_0=0$ and $\delta_{n+1}=1$, and the Coulomb interaction terms $1/|\delta_{k}-\delta_{j}|$ are replaced by the Gaussian terms appearing in Eq. (\ref{chi}). We also set all the tolerances to $10^{-14}$. The pseudo-code describing the basic steps of the optimization is given below, where are clearly specified the optimization variables, objective function, and ordering constraints. The initialization was made using the analytical UDD timings, but we have also verified the convergence to global optima using a multi-start strategy. Additionally, we have further verified the results by numerically solving the optimality conditions (\ref{optimality}), but observed that this approach requires more computational time.

\begin{algorithm}[H]
\caption{Optimization Procedure for Gaussian Dynamical Decoupling (GDD) Timings}
\label{alg:gdd_opt}
\begin{algorithmic}[1]
\Require Number of pulses $n$, cutoff frequency $\omega_c$, total evolution time $t$
\Ensure Optimal pulse timings $\boldsymbol{\delta}^*_{\text{GDD}} = (\delta_1^*, \delta_2^*, \dots, \delta_n^*)$
\Statex
\State \textbf{Initialize:} Set initial guess using analytical UDD timings:
\For{$j = 1, \dots, n$}
    \State $\delta^{(0)}_j \leftarrow \sin^2\left[\frac{\pi j}{2(n+1)}\right]$
\EndFor
\Statex
\State \textbf{Define Constraints:}
\State Boundary limits: $0 \leq \delta_j \leq 1$ for all $j \in \{1, \dots, n\}$
\State Sequential ordering: $\delta_j - \delta_{j+1} \leq 0$ for $j \in \{1, \dots, n-1\}$
\Statex
\State \textbf{Define Cost Function:}
\Function{Decoherence}{$\boldsymbol{\delta}, n, \omega_c, t$}
    \State Set boundary locations: $\delta_0 \leftarrow 0$, $\delta_{n+1} \leftarrow 1$
    \State Set pulse coefficients: $q_0 \leftarrow 0$, $q_{n+1} \leftarrow 0$; $q_j \leftarrow 1$ for $j \in \{1, \dots, n\}$
    \State $\chi \leftarrow 0$
    \For{$j = 0, \dots, n$}
        \For{$k = j+1, \dots, n+1$}
            \State $\chi \leftarrow \chi + 2^{q_j+q_k+1} (-1)^{j+k} \exp\left(-\left[\frac{\omega_c t (\delta_k - \delta_j)}{2}\right]^2\right)$
        \EndFor
    \EndFor
    \State \Return $\chi$
\EndFunction
\Statex
\State \textbf{Execute Optimization:}
\State Solve the constrained nonlinear minimization problem (e.g., via SQP algorithm):
\State $\boldsymbol{\delta}^*_{\text{GDD}} \leftarrow \arg\min_{\boldsymbol{\delta}} \, \textsc{Decoherence}(\boldsymbol{\delta}, n, \omega_c, t)$
\State \quad \textbf{subject to} boundary limits and sequential ordering constraints
\Statex
\State \Return $\boldsymbol{\delta}^*_{\text{GDD}}$
\end{algorithmic}
\end{algorithm}

\begin{figure}[p]
 \centering
\begin{subfigure}[t!]{0.5\textwidth}
    \centering\vspace{0cm}\caption{}\includegraphics[width=\linewidth]{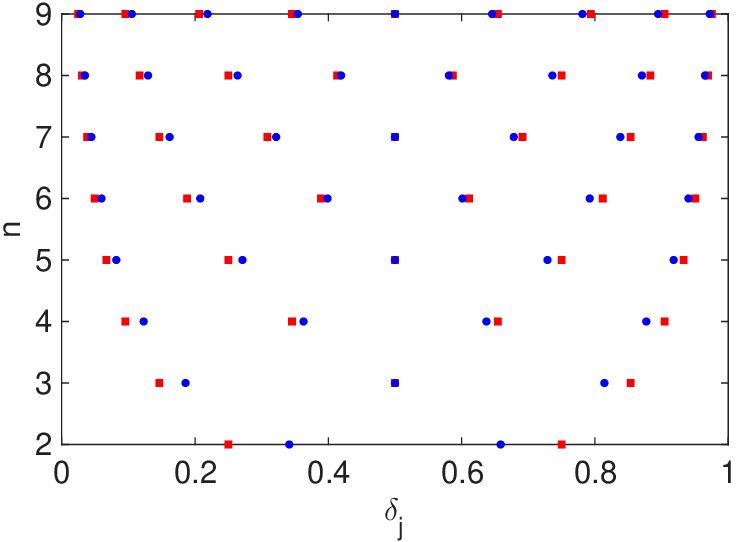}\label{fig:t1} \\
\end{subfigure}
\begin{subfigure}[c]{0.5\textwidth}
   \centering\vspace{0cm}\caption{}\includegraphics[width=\linewidth]{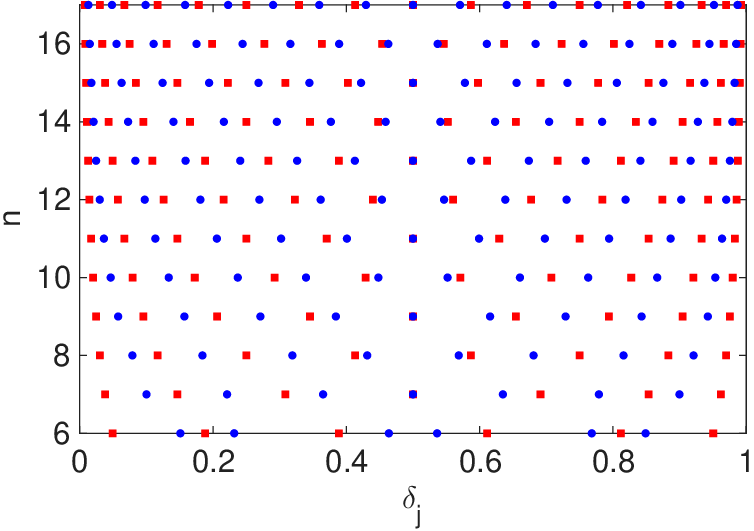}\label{fig:t3}  \\
\end{subfigure}
\begin{subfigure}[t!]{0.5\textwidth}
    \centering\vspace{0cm}\caption{}\includegraphics[width=\linewidth]{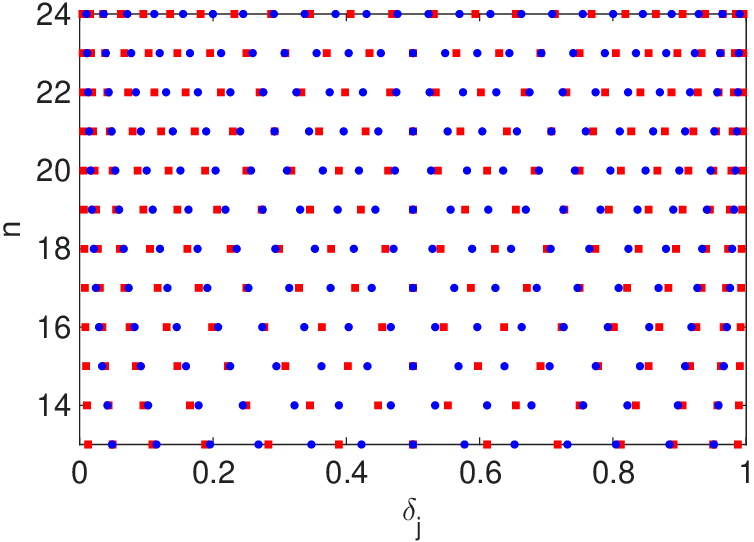}\label{fig:t5}
\end{subfigure}
\caption{Pulse timings $\delta_j = t_j/t$ for UDD (red squares) and the GDD derived here (blue circles), for various number of pulses $n$ and three different total evolution times: (a) $t = 1 \ \text{ps}$, (b) $t = 3 \ \text{ps}$, and (c) $t = 5 \ \text{ps}$.}
\label{fig:timings}
\end{figure}

The results are displayed in Fig. \ref{fig:timings}, where each subfigure corresponds to a different duration, $t = 1 \ \text{ps}$ [Fig. \ref{fig:t1}], $t = 3 \ \text{ps}$ [Fig. \ref{fig:t3}], and $t = 5 \ \text{ps}$ [Fig. \ref{fig:t5}]. Within each subfigure we show on the horizontal axis the GDD timings with blue circles, for various pulse numbers $n$ indicated on the vertical axis. We also display for comparison the corresponding UDD pulse timings with red squares. Observe that the GDD and UDD sequences are in general quite distinct, and only for the shorter time $t = 1 \ \text{ps}$ and larger $n$ they appear to converge somehow.

\begin{figure}[p]
 \centering
\begin{subfigure}[t!]{0.5\textwidth}
    \centering\vspace{0cm}\caption{}\includegraphics[width=\linewidth]{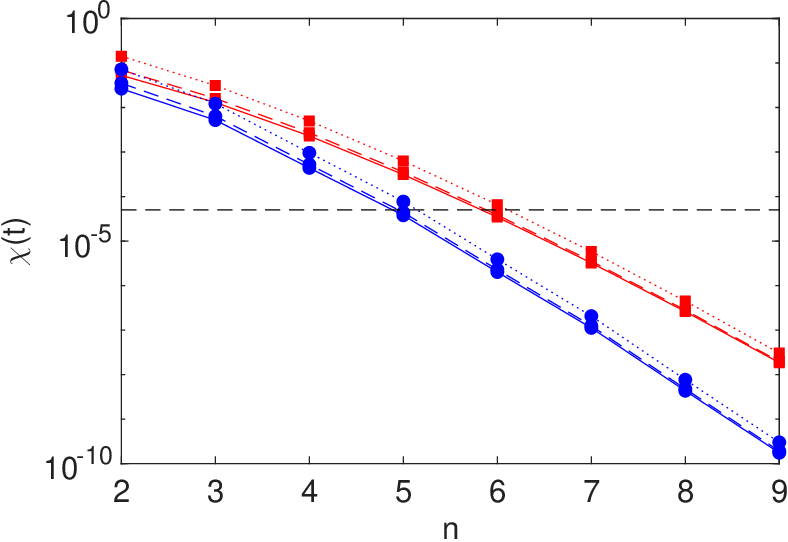}\label{fig:perf1} \\
\end{subfigure}
\begin{subfigure}[c]{0.5\textwidth}
   \centering\vspace{0cm}\caption{}\includegraphics[width=\linewidth]{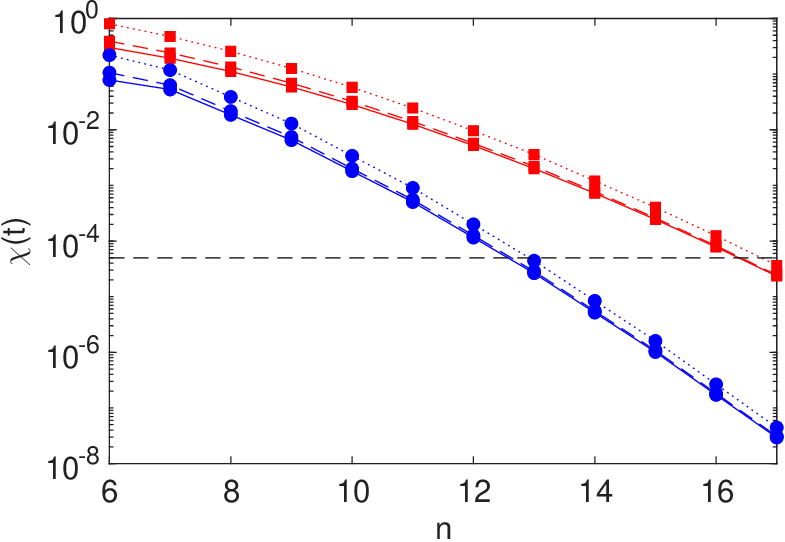}\label{fig:perf3} \\
\end{subfigure}
\begin{subfigure}[t!]{0.5\textwidth}
    \centering\vspace{0cm}\caption{}\includegraphics[width=\linewidth]{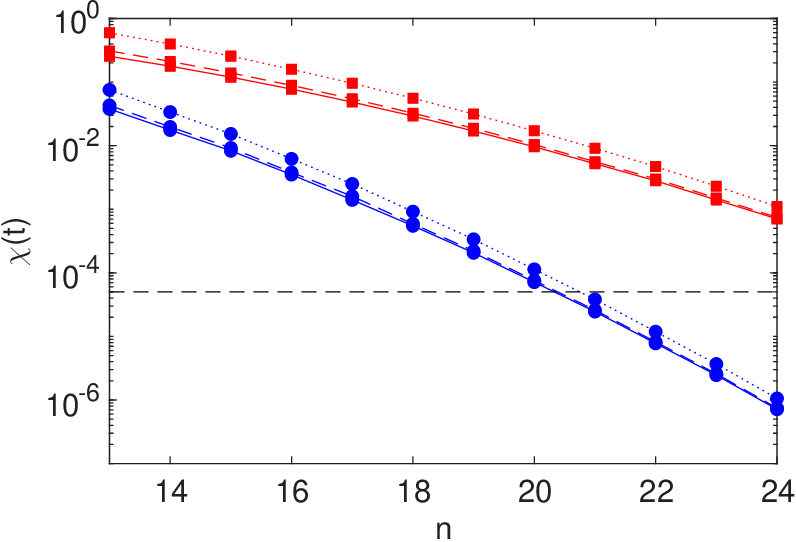}\label{fig:perf5}
\end{subfigure}
\caption{Decoherence function $\chi(t)$ for UDD (red squares) and GDD (blue circles), as a function of the pulse number $n$, for three total evolution times: (a) $t = 1 \ \text{ps}$, (b) $t = 3 \ \text{ps}$, and (c) $t = 5 \ \text{ps}$. The different curves within each subfigure correspond to different bath temperatures: $T = 10 \ \text{K}$ (solid), $T = 20 \ \text{K}$ (dashed), and $T = 50 \ \text{K}$ (dotted). The horizontal lines mark the threshold $10^{-4}/2$.}
\label{fig:performance}
\end{figure}

In Fig. \ref{fig:performance} we plot the decoherence function $\chi(t)$, evaluated for the GDD (blue circles) and UDD (red squares) sequences using the \emph{exact} spectral function (\ref{spectral}) in the integral (\ref{chi_int}) and not the Gaussian approximation (\ref{gaussian}), as a function of the pulse number $n$. We consider the same three total evolution times as before, $t = 1 \ \text{ps}$ [Fig. \ref{fig:perf1}], $t = 3 \ \text{ps}$ [Fig. \ref{fig:perf3}], and $t = 5 \ \text{ps}$ [Fig. \ref{fig:perf5}], and for each $t$ the pulse numbers $n$ used in Fig. \ref{fig:timings}. Additionally, for each evolution time $t$ and pulse number $n$ we display results for three different temperatures, $T = 10 \ \text{K}$ (solid line), $T = 20 \ \text{K}$ (dashed line), and $T = 50 \ \text{K}$ (dotted line).
We observe that GDD, specifically tailored to the spectral density under consideration, outperforms the universal UDD in all the displayed cases, achieving a smaller decoherence function $\chi(t)$ and thus a higher decoherence factor $e^{-2\chi(t)}$. Also, the decoherence function decreases with the pulse number and increases with temperature. The improvement achieved by GDD over UDD becomes more apparent as the number of pulses increases, as well as for the longer evolution times. For both sequences, as the evolution time increases, more pulses are necessary to achieve the same level of decoherence suppression. Specifically, the horizontal lines mark the threshold $10^{-4}/2$, corresponding to $e^{-2\chi(t)} \approx 0.9999$. The numbers of pulses needed by GDD and UDD to reach this threshold are, respectively, $5$ and $6$ for $t = 1 \ \text{ps}$, $13$ and $17$ for $t = 3 \ \text{ps}$, and $21$ and $> 24$ for $t = 5 \ \text{ps}$.

\begin{figure}[p]
 \centering
\begin{subfigure}[t!]{0.5\textwidth}
    \centering\vspace{0cm}\caption{}\includegraphics[width=\linewidth]{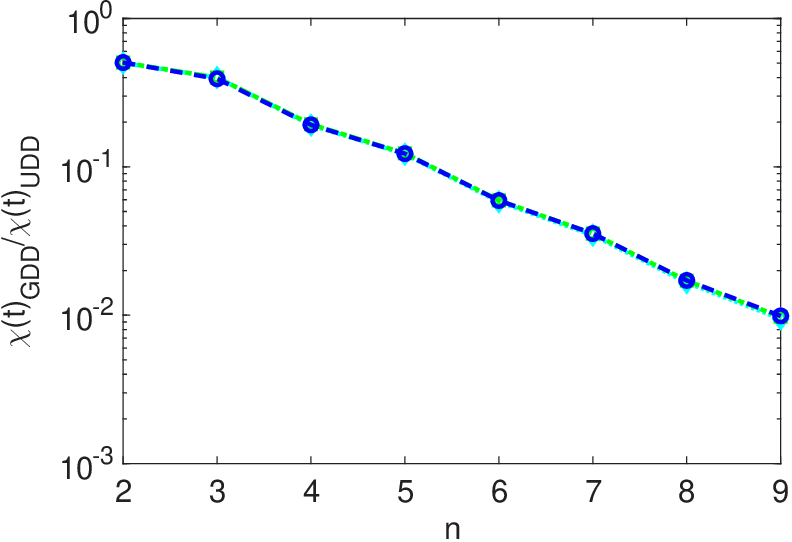}\label{fig:rat1} \\
\end{subfigure}
\begin{subfigure}[c]{0.5\textwidth}
   \centering\vspace{0cm}\caption{}\includegraphics[width=\linewidth]{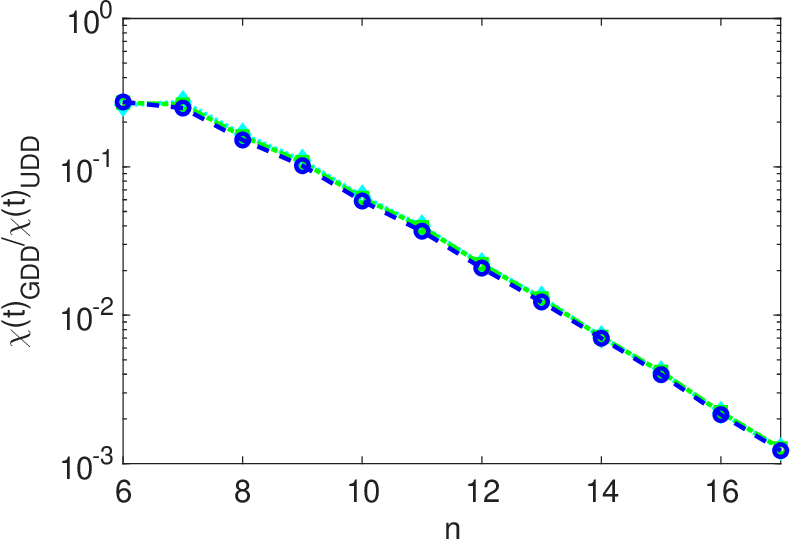}\label{fig:rat3} \\
\end{subfigure}
\begin{subfigure}[t!]{0.5\textwidth}
    \centering\vspace{0cm}\caption{}\includegraphics[width=\linewidth]{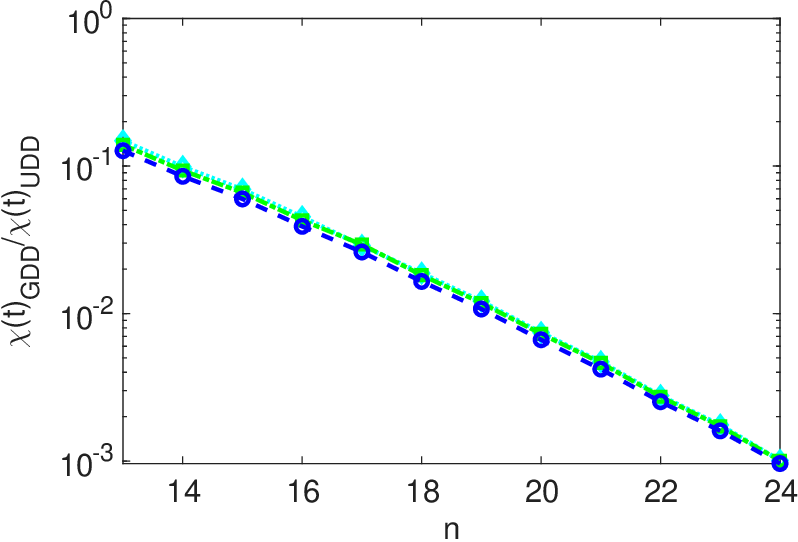}\label{fig:rat5}
\end{subfigure}
\caption{Improvement of GDD over UDD expressed via the ratio of the corresponding decoherence functions, versus the pulse number $n$, for three total evolution times: (a) $t = 1 \ \text{ps}$, (b) $t = 3 \ \text{ps}$, and (c) $t = 5 \ \text{ps}$. The different curves within each subfigure correspond to different bath temperatures:
$ T = 10 \ \text{K} $ (diamonds, cyan dotted line), $ T = 20 \ \text{K} $ (squares, green dashed-dotted line), and $ T = 50 \ \text{K} $ (circles, blue dashed line).}
\label{fig:ratio}
\end{figure}

The improvement of GDD over UDD is further highlighted in Fig. \ref{fig:ratio}, displaying the ratio of the corresponding decoherence functions versus the pulse number $n$, for the three evolution times considered, $t = 1 \ \text{ps}$ [Fig. \ref{fig:rat1}], $t = 3 \ \text{ps}$ [Fig. \ref{fig:rat3}], and $t = 5 \ \text{ps}$ [Fig. \ref{fig:rat5}]. The different curves within each subfigure correspond to the different bath temperatures previously used, $ T = 10 \ \text{K} $ (diamonds, cyan dotted line), $ T = 20 \ \text{K} $ (squares, green dashed-dotted line), and $ T = 50 \ \text{K} $ (circles, blue dashed line). We observe that for the smallest duration the curves corresponding to different temperatures collapse to a single line, but as the duration increases they start to separate, with a higher improvement (lower ratio) achieved for higher temperatures. For $t = 1 \ \text{ps}$ the ratio is about $1/2$ at $n=2$, then drops to one and two orders of magnitude at $n=5$ and $n=9$, respectively. For $t = 3 \ \text{ps}$ the ratio is around $1/4$ at $n=6$, then drops to two and three orders of magnitude at $n=13$ and $n=17$, respectively. For $t = 5 \ \text{ps}$ the ratio is around one order of magnitude at $n=13$, then drops to two and three orders of magnitude at $n=19$ and $n=24$, respectively.

We close with a remark regarding the experimental feasibility of the proposed DD scheme. Observe from Fig. \ref{fig:timings}, especially for the cases with larger numbers of pulses, that the UDD timings tend to be more closely packed near the edges of the normalized interval, while the GDD points are more uniformly distributed. This suggests that minimum interpulse-spacing constraints should affect GDD less severely than UDD. For GDD, the most packed case considered here is that with $n = 9$ pulses spread over the interval $t = 1 \ \text{ps}$, with shortest interpulse distance around $80 \ \text{fs}$. For the corresponding UDD sequence, the shortest interpulse spacing is about $24 \ \text{fs}$. Using a Ti:sapphire laser, which can produce pulses as short as $10 \ \text{fs}$, the effect of finite pulse widths can be minimized.
The locally optimized dynamical decoupling (LODD) scheme of Ref. \cite{Biercuk09} has been implemented experimentally, where the pulse locations are numerically optimized for a given experimental noise environment and outperform the universal UDD sequence for the specific noise conditions. Analogously, we expect that the proposed GDD scheme can also be implemented experimentally.

\section{Conclusion and Future Work}
\label{sec:conclusion}

We considered a quantum-dot qubit coupled to a bath of phonons with a cubic spectral density function with Gaussian cutoff. For this spectral density we optimized the timings of $\pi$-pulses in a dynamical decoupling sequence, deriving optimality conditions which can be solved numerically. Using the numerical solution for the optimal pulse locations we demonstrated that the optimized sequence outperforms Uhrig dynamical decoupling, which does not take account of the particular noise spectrum. This work may be exploited in quantum technology applications involving quantum dots, where prolonging the life of qubits against decoherence is a crucial task. A possible continuation of the present study is to exploit machine learning methods \cite{KoutromanosCPC25} to find the optimal pulse timings while propagating the non-Markovian quantum dynamics using the time-evolving matrix product operator (TEMPO) method \cite{TEMPO}, which is suitable for Caldeira–Leggett type of systems \cite{Caldeira83}, as the one considered here. We have employed TEMPO in our recent work \cite{Kosionis25} for population inversion in the quantum-dot qubit using shortcut to adiabaticity pulses.



\medskip

%
\bibliographystyle{elsarticle-num}
\bibliography{ref}



\end{document}